\documentclass[ngerman,english,a4paper,10pt,twocolumn]{article}
\usepackage[T1]{fontenc}
\usepackage{babel}
\usepackage[a4paper,margin=18mm,top=20mm,bottom=22mm,columnsep=7mm]{geometry}
\usepackage{lmodern}
\usepackage{microtype}
\usepackage{amsmath,amssymb}
\usepackage{xcolor}
\usepackage{graphicx}
\usepackage{siunitx}
\usepackage{booktabs}
\usepackage[hidelinks]{hyperref}

\DeclareSIUnit{\fps}{fps}
\DeclareSIUnit{\pixel}{pixel}
\DeclareSIUnit{\bit}{bit}
\DeclareSIUnit{\cyclesperpixel}{cycles/pixel}

\newcommand{\dd}{\mathrm{d}}
\newcommand{\MTF}{\mathrm{MTF}}
\newcommand{\SFR}{\mathrm{SFR}}
\newcommand{\NPS}{\mathrm{NPS}}
\newcommand{\NEQ}{\mathrm{NEQ}}

\newcommand{\OIG}{\mathrm{OIG}}
\newcommand{\SR}{\mathrm{SR}}
\newcommand{\SNRi}{\mathrm{SNR}_{\mathrm{i}}}

\newcommand{\dlim}{\mathrm{dl}}
\newcommand{\Vpp}{V_{\!P\text{-}P}}

\title{Emerging new metrics to link Optical Quality and
  Computer Vision Performance\\[4pt]
  \large Neue Metriken zur Verkn\"upfung von optischer Qualit\"at und
  der Leistungsf\"ahigkeit von Computer Vision}
\author{Alexander Braun\\[3pt]
  \small Hochschule D\"usseldorf, Fachbereich Elektro- und
  Informationstechnik, M\"unsterstr.~156, 40476 D\"usseldorf, Germany\\
  \small alexander.braun@hs-duesseldorf.de, ORCID:
  \url{https://orcid.org/0000-0002-8358-0578}}
\date{Preprint, submitted to \emph{tm -- Technisches Messen}}

\begin{document}
\twocolumn[
\maketitle
\begin{center}\begin{minipage}{0.9\textwidth}\small
\textbf{Abstract.} The optical quality of camera systems is
characterised by the modulation transfer function (MTF), usually reduced to 
 a single-point metric such as MTF50. These metrics were devised for human
viewers and are limited predictors of neural-network performance in
computer vision. The gap matters most in automotive end-of-line testing,
where millions of camera modules are accepted or scrapped against such a
metric. This review traces a development that began decades ago in
photographic science and medical imaging and has gathered pace over the
last several years: the move towards \emph{integral} metrics that evaluate
the entire frequency response and, in part, the noise spectrum. We give a
unified mathematical description of the four candidates -- Strehl ratio,
optical informative gain, Shannon information capacity and ideal-observer
signal-to-noise ratio -- and show that they form a
single family. We summarise the correlation evidence, discuss
critically what it establishes, and identify the properties a metric needs
to carry a production pass/fail decision. The article presents a
perspective rather than novel results and recommends qualifying camera
systems with at least one integral metric alongside the single-point MTF metric now, to
accumulate the correlation data a future perception-aware inspection limit
will require.


\medskip\selectlanguage{ngerman}%
\noindent\textbf{Zusammenfassung.} Die optische Qualit\"at von Kamerasystemen wird
\"uber die Modulations\"ubertragungsfunktion (MTF) und ihr
messtechnisches Gegenst\"uck, die Spatial Frequency Response (SFR),
charakterisiert, meist verk\"urzt auf eine Einzelpunkt-Metrik wie MTF50.
Diese Metriken wurden f\"ur den menschlichen Betrachter entworfen und sagen
die Leistungsf\"ahigkeit neuronaler Netze in der Bildverarbeitung nur
eingeschr\"ankt vorher. Besonders teuer ist diese L\"ucke in der
automobilen Bandende-Pr\"ufung, in der Kameramodule in
Millionenst\"uckzahlen gegen eine solche Metrik gepr\"uft werden. Dieser \"Ubersichtsbeitrag zeichnet eine Entwicklung nach, deren
Wurzeln zwei Jahrzehnte in die fotografische Wissenschaft und weiter
in die medizinische Bildgebung zur\"uckreichen und die in den letzten
Jahren an Fahrt gewonnen hat: die Hinwendung zu \emph{integralen}
Metriken, die den gesamten Frequenzgang und teilweise das
Rauschspektrum bewerten. Wir geben eine einheitliche mathematische
Beschreibung der vier Kandidaten --
Strehl-Verh\"altnis, Optical Informative Gain,
Shannon-Informationskapazit\"at und
Ideal-Observer-Signal-Rausch-Verh\"altnis -- und zeigen, dass sie eine
einzige Familie bilden. Wir fassen die Korrelationsevidenz
zusammen, diskutieren kritisch, was daraus folgt, und benennen die
Eigenschaften, die eine Metrik haben muss, um eine Fertigungsentscheidung
zu tragen. Der Beitrag bietet eine Perspektive und keine neuen Ergebnisse
und empfiehlt, Kamerasysteme ab jetzt zus\"atzlich zur Einzelpunkt-MTF mit
mindestens einer integralen Metrik zu qualifizieren, um die
Korrelationsdaten zu sammeln, die eine k\"unftige perzeptionsbewusste
Pr\"ufgrenze ben\"otigen wird.

\smallskip\noindent\textbf{Schlagw\"orter:} Bildqualit\"at,
Modulations\"ubertragungsfunktion, Spatial Frequency Response,
Informationskapazit\"at, Strehl-Verh\"altnis, Ideal Observer, Noise
Equivalent Quanta, Bandende-Pr\"ufung, Fahrerassistenzsysteme, Computer
Vision
\selectlanguage{english}
\end{minipage}\end{center}
\vspace{1.5em}
]

\section{Introduction}\label{sec:intro}

Every front-looking automotive camera is a safety-relevant component built
in high volume, and its output is consumed not by a human but by a learned
algorithm. Throughout this article, computer vision (CV) means perception
by a trained neural network, whether a convolutional architecture or a
vision transformer. The optical quality of such a camera therefore has to
be specified against a criterion that says something about how well the
network will subsequently perform. The community has spent the last decade
building the measurement infrastructure for that task: IEEE~2020, formerly
P2020, is now approved and published as a standard for automotive image
quality \cite{ieee2020}, and it defines a substantial catalogue of
measurement procedures for automotive imaging.

An important metric of that catalogue is the modulation transfer
function (MTF), respectively its measured counterpart, the spatial
frequency response (SFR)\footnote{MTF and SFR are used synonymously
throughout. SFR is the more careful term whenever the measurement derives
from a non-harmonic target such as a slanted edge.}. In industrial practice
the full MTF curve is almost never used. What is used is a single-point metric extracted
from it -- most commonly MTF50, sometimes MTF20, or the MTF at a fixed
fraction of the Nyquist frequency (``at half Nyquist''). A production line needs a
Boolean gate, and a Boolean gate needs a number and a limit. This follows from the way process capability and inspection characteristics are defined in the automotive quality framework
\cite{iatf16949,vda63}. At end-of-line (EOL) testing, a measured value
above the limit means the module is shipped with the implicit promise that
it will not cause harm in the field. A value below the limit means the
module is reworked or, more commonly, destroyed -- discarding the maximum
possible added value. This threshold is where the money is
\cite{braun2022,mueller2023}.

The difficulty with that threshold is that MTF50 was developed for a different observer. It
was introduced as a correlate of perceived sharpness for a human viewer,
and in that role it works well, because that viewer is well characterised.
The contrast sensitivity function (CSF) of Campbell and Robson
\cite{campbell1968} gives the contrast threshold of the human visual
system as a function of spatial frequency -- a band-pass response peaking
at a few cycles per degree -- and Barten \cite{barten1999} showed how far
perceived image quality follows from the MTF seen through that filter. It
is worth noting that the mature human-observer metrics are themselves
integrals: Barten's square-root integral \cite{barten1990} integrates the
CSF-weighted MTF over spatial frequency, and a single-number read-out such
as MTF50 is a shortcut even by that standard. A neural network responds to
a different combination of image properties and weighs frequency regimes
differently than the CSF does. Its sensitivity function is not known, is
not fixed, and depends on the objects it is trained to find.
Sec.~\ref{sec:snri} returns to this point, where the spectrum of the
object to be detected takes the place the CSF holds for the human viewer.

Two lenses with identical MTF50 can therefore yield different CV
performance, and several studies have documented this
\cite{mueller2022,mueller2023,wolf2023,geever2026}. The correlation between
single-point metric and network performance is strong when the optical
degradation is strong, and it becomes unreliable exactly in the regime that
matters for mass production, namely the narrow band of quality variation
caused by production tolerances \cite{mueller2023,mueller2026tpami}.

An answer has been forming for a long time, and it has recently gathered
pace. Its roots go back two decades in photographic science, and further
still if the medical-imaging literature is counted (Sec.~\ref{sec:lineage}).
What is recent is that it has been brought to bear on automotive cameras and
on learned perception, and that the work has accelerated over the last
several years. The proposals differ in their derivation, but they share one
structural feature: they are \emph{integral} metrics. Rather than reading a
single point off the MTF curve, they integrate the curve -- or a
noise-weighted version of it -- over spatial frequency, and thereby retain
information that any single-point read-out discards. Four such metrics are
currently in play: the Strehl ratio, the optical informative gain (OIG),
the Shannon information capacity, and the ideal-observer signal-to-noise
ratio ($\SNRi$).

A recurring theme is that none of these metrics is actually new: the
Strehl ratio dates from 1894 and belongs to astronomical optics
\cite{strehl1894}, and the whole noise-equivalent-quanta and
ideal-observer apparatus was developed in medical imaging in the 1980s and
1990s \cite{cunningham1999,icru54}. What is new is that they can now be
measured conveniently on a slanted edge \cite{koren2024} or on a
dead-leaves target \cite{jenkin2024}, and that studies exist that
checked them against neural-network performance.

The present article is a theory-oriented extension of \cite{braun2026fbv}.
Sec.~\ref{sec:sota} states the problem: why the quality process demands a
single number, what the evidence says against the one in use, and why the mapping
from optics to CV performance is itself a moving target.
Sec.~\ref{sec:metrics} traces the four metrics to their three lineages and
writes them in one integral form. Sec.~\ref{sec:evidence}
collects the published correlation evidence and assesses critically what it
establishes. Sec.~\ref{sec:discussion} measures the candidates against the
requirements of a production inspection limit, and
Sec.~\ref{sec:summary} states a recommendation.

\section{Problem statement and state of the art}\label{sec:sota}

\subsection{Why industry requires a single number}\label{sec:scalar}

The requirement for a single number comes not from optics but from the automotive
quality process. Under IATF~16949 \cite{iatf16949} a characteristic
relevant to a safety function must be specified as an inspection
characteristic: a measurand with a nominal value, a tolerance interval and a
documented measurement capability, applied to each part by comparing one
measured value against one limit. The process audit of VDA~6.3 \cite{vda63} then asks, for every such
characteristic, whether the measuring equipment is capable, whether the
inspection is carried out as planned, and whether the results are
traceable -- questions that presuppose a number and a limit as much as the
standard does.

Three requirements follow. The metric must reduce to a single number per
device under test. A limit must exist, which requires monotonicity in the
quantity of interest -- here, perception performance -- across the whole
tolerance window. And it must be measurable within the tact time of an EOL
station, from a chart that fits the available working distance. MTF50 satisfies the first and third, and is assumed to satisfy
the second. It is that assumption which the rest of this section examines,
and against which the candidates of Sec.~\ref{sec:metrics} are measured in
Sec.~\ref{sec:discussion}.

\subsection{The evidence that single-point MTF metrics fail}\label{sec:fail}

The relationship between MTF50 and CV performance has to be stated at two
different resolutions. Across a wide range of optical quality the
relationship holds. M\"uller et al.\ \cite{mueller2026tpami} sampled
\num{100} real lenses spanning a large range of achievable quality,
defined lens quality as the field-averaged MTF50, applied the resulting
point spread functions (PSF) to ImageNet and MSCOCO, and found lens
quality and model accuracy strongly correlated -- a Pearson coefficient of
\num{0.86} and a Kendall rank coefficient of \num{0.81} for
classification, and \num{0.84} and \num{0.65} for detection, the latter at
$p$-values close to zero. 
 
The relationship fails at the resolution at which EOL testing operates.
At a given optical quality the spread of CV performance depends on the
concrete \emph{form} of the PSF: the aberration type -- astigmatism,
defocus, coma -- matters independently of quality. Two lenses that an EOL
station would score identically can therefore differ in the aberration
composition the network actually responds to, and perform differently in
the field. The single-point MTF50 value does not resolve these differences.

The consequence is visible in individual cases. M\"uller and Braun
\cite{mueller2023} report two degradation algorithms yielding MTF values
of \SI{22}{\percent} and \SI{40}{\percent} at \SI{0.2}{\cyclesperpixel}
-- a difference that in an automotive quality process would separate a
fail from a pass -- with person-detection confidences of
\SI{91.3}{\percent} and \SI{90.2}{\percent}, the lower MTF giving the
marginally higher confidence. An earlier study \cite{mueller2022}
corroborates this: the average precision of the detector proved robust
against the level of approximation inside the simulated lens model, while
the MTF depended distinctly on that level -- MTF and average precision
disagree about what matters. Wolf et al.\ \cite{wolf2023} reach the same
conclusion from the windshield side: from the refractive power or the MTF
at half Nyquist, the performance of a segmentation network cannot be
inferred unambiguously. Geever et al.\ \cite{geever2026} quantify the
spread on a larger sample, obtaining a Spearman rank correlation of
\num{0.65} between MTF50 and detection accuracy, with a wide band of
accuracies at any given MTF50 and a wide band of MTF50 values at any given
accuracy. They cite Liu et al.\ \cite{liu2022} for the same observation.

A separate observation shows that the problem is not only one of spread.
Koren \cite{koren2024} measured MTF50 on one and the same \num{24}~MP
camera under five ISP filter settings, from a mild low-pass filter to
strong sharpening (his Tabs.~2 and~3). MTF50 varies by a factor of
\num{3.4}, from \num{0.160} to \SI{0.541}{\cyclesperpixel}, without any
change to the optics, while the information capacity of
Sec.~\ref{sec:infocap} stays within \SI{7}{\percent}. Since sharpening
amplifies noise along with the signal, and the strongest MTF50 in that set
comes from the strongest sharpening, an MTF50 limit can be met by ISP
processing rather than by optics. This is the cleanest available
demonstration that MTF50 is not measuring the quantity of interest, and
Sec.~\ref{sec:evidence} returns to it from the other side.

In summary, the evidence that MTF50 does not predict CV performance for
driver-assistance cameras at the resolution that matters is accumulating.
The aberrations that production tolerances actually produce are not
captured by MTF50 but do influence CV performance. Conversely, MTF50 values
differing by a factor of three have been shown not to influence it at
all.

\subsection{CV performance is a moving target}\label{sec:movingtarget}

One caveat has to be stated before any replacement metric is proposed. The
mapping from optical quality to CV performance is not a static property of
the optics alone, because optical quality can be taken into account during
training and, increasingly, during optical design itself.

The design side has a decade of work behind it, conducted largely by three
groups. Sitzmann et al.\ \cite{sitzmann2018} treated the optical element and
the reconstruction network as one differentiable system and optimised them
jointly against a task loss. The same idea has since been carried to
thin-plate optics with a wide field of view \cite{peng2019}, to full
compound lenses through differentiable ray tracing \cite{sun2021}, and to
tasks rather than image fidelity, with Chang and Wetzstein \cite{chang2019}
optimising a lens jointly with a depth-estimation and 3D-detection network.
For the automotive case Tseng et al.\ \cite{tseng2021} optimised compound
optics together with a hardware ISP and a detection network, and reported
designs that outperform classically optimised optics on object and
traffic-light detection. Most recently, Dai et al.\ \cite{dai2025} have
begun to fold manufacturing and assembly tolerances into that optimisation,
which addresses the gap between the designed and the fabricated system
directly.

The training side needs no change to the optics. M\"uller et al.\ use
optical point spread functions as a data augmentation, OpticsAugment, and
report an average gain of \SI{18}{\percent} on realistic aberration
corruptions, with part of that robustness transferring to unrelated
corruptions \cite{mueller2023arow,mueller2026tpami}. The augmentation of
Dornik et al.\ \cite{dornik2026} is fast enough to be applied inside the
training loop across a wide range of optical states, and recovers a
substantial part of the performance lost to optical blur. In some special cases, 
the performance on the baseline dataset increases \emph{above} nominal 
with the augmented training, indicating that robustness to optical blur 
helps in un-blurred cases, too. 

If the loss caused by blur is relevantly recoverable by training, then any
metric computed on the optics predicts at best an upper bound on the loss
that will actually be observed, and the quantity a production line should be
gating may be robustness rather than sharpness. On the other hand, series
production cannot currently re-train per production lot, and a camera module
is qualified against a network that was frozen long before. While the
research points this way, it is not yet implemented nor implementable in its
current form in industry practice. For the present, the optics-only view
remains the operative one, and the metrics below are formulated within it.

\section{Emerging new metrics}\label{sec:metrics}

\subsection{Three lineages}\label{sec:lineage}

The four metrics are not one emerging idea but three research traditions
converging on automotive metrology. The first lineage is \emph{astronomical and instrumental optics}. The
Strehl ratio was introduced by Strehl in his 1894 monograph on the theory
of the telescope \cite{strehl1894} and restated in the instrument
literature a few years later \cite{strehl1902}. It has been standard
practice in telescope and lithography qualification ever since, and is
treated in every textbook of Fourier optics \cite{goodman}. It was applied
to ADAS optics for the first time by Wolf et al.\ \cite{wolf2023}, who
also derive the OIG from it by passing from the first to the second moment
of the intensity distribution (Sec.~\ref{sec:oig}).

The second lineage is \emph{medical imaging}. The noise-equivalent
quanta (NEQ), the detective quantum efficiency and the ideal observer were
developed for radiography from the 1970s on and codified in ICRU
Report~54 \cite{icru54}. Cunningham and Shaw \cite{cunningham1999} give
the definitive account of the signal- and noise-transfer chain that
underlies them. The link between NEQ and Shannon information capacity was
found independently in nuclear medicine and digital mammography before it
reached photographic metrology, as Koren \cite{koren2024} notes. The
transfer of this branch into automotive imaging is due to Jenkin and Kane:
\cite{jenkin2018} imports the Johnson criteria, a full radiometric
signal-and-noise model and an information-theoretic ranking into ADAS
camera specification. Kane \cite{kane2019} formulates the ideal-observer
detection problem for automotive object sizes. Finally,
\cite{jenkin2019,jenkin2021} carry the detectability index into the
IEEE~2020 discussion, in direct comparison with the contrast-detection
metrics that group was pursuing (Sec.~\ref{sec:cta}).

The third lineage is \emph{photographic information theory}. Information
capacity as a figure of merit for a photographic system goes back to Shaw
\cite{shaw1962} and to Dainty and Shaw's monograph \cite{daintyshaw1974},
was revived for digital cameras by Cao et al.\ at DxO \cite{cao2010}, and
was made measurable on a standard slanted-edge target by Koren
\cite{koren2020,koren2023,koren2024}, whose noise-power-spectrum
measurement from the edge itself (Sec.~\ref{sec:infocap}) is the step that
turned a theoretical figure of merit into a laboratory quantity. Keelan et
al.\ \cite{keelan2016} had earlier connected the same apparatus to
perceptual image quality.

A fourth tradition predates all three and is easy to overlook, because it
was aimed at the wrong observer. Visual psychophysics established the
contrast sensitivity function (CSF) as the frequency-domain description of
human vision \cite{campbell1968,barten1999}, and Barten's square-root
integral (SQRI) \cite{barten1990} turned it into an image-quality metric:
the display MTF is integrated over spatial frequency, weighted by the
modulation threshold of the eye -- the reciprocal of the CSF -- and
normalised so that the result is expressed in just-noticeable differences.
SQRI correlates linearly with subjective quality ratings across a range of
published display experiments. The integral-over-frequency move is
therefore not new at all, and it was made first for the human observer.

What is genuinely new is thus not the metrics. It is, first, that they
became conveniently measurable -- on a slanted edge \cite{koren2024} or on
a dead-leaves target \cite{jenkin2024} -- and, second, that somebody
finally checked them against neural-network performance
\cite{wolf2023,geever2026}. It is also new that the three lineages can be
seen to be talking about one object, which is the subject of the next
subsection.

\subsection{A common structure}\label{sec:common}

\begin{figure*}[t]
  \centering
  \includegraphics[width=\textwidth]{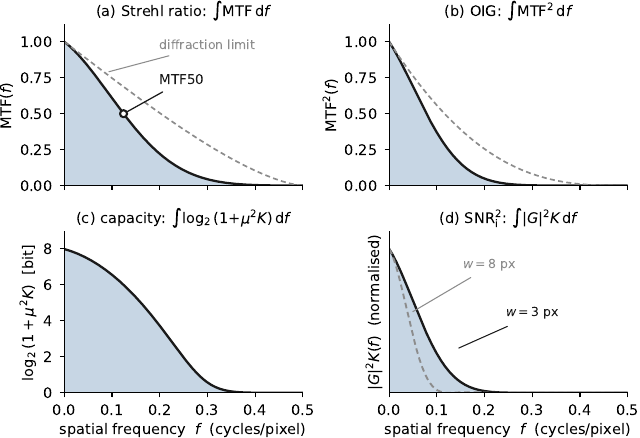}
  \caption{The common structure of the four metrics. The same system MTF
    (solid) is used throughout. Each metric is the area under a different
    function of it. (a) The Strehl ratio integrates the MTF itself and
    normalises to the diffraction limit (dashed). (b) The OIG integrates
    $\MTF^{2}$ against the same reference, which makes it sensitive to the
    shape of the point spread function rather than only to the energy in its
    core. (c) The information capacity applies a logarithmic nonlinearity to
    the noise-weighted kernel $K(f) = \SFR^{2}(f)/\NPS(f)$ and needs no
    reference. (d) $\SNRi^{2}$ weights $K(f)$ by the spectrum of the object
    to be detected, so it is a curve over object width $w$ rather than a
    single number. Larger objects concentrate the useful information at
    lower frequencies. MTF50, marked in (a), is by contrast one abscissa
    value. Vertical scales differ between panels, so areas are not
    comparable across them. Illustrative curves, not measured data.}
  \label{fig:integralidea}
\end{figure*}

All four metrics evaluate the transfer behaviour of the system over a
frequency band instead of at a single frequency. Let $\vec f=(f_x,f_y)$
be the two-dimensional spatial frequency in cycles per pixel and
$f=|\vec f|$ its modulus. A quantity written as a function of $f$ alone,
such as a measured $\SFR(f)$ or noise power spectrum $\NPS(f)$, is a
one-dimensional slice along the orientation of the measurement, which is
all a slanted edge delivers. Where it enters a two-dimensional integral it
is taken to be rotationally symmetric. Let further $\MTF(\vec f)$ be the
modulus of the
optical transfer function of the system under test, $\MTF_{\dlim}(\vec f)$
that of the diffraction-limited system of the same aperture and
wavelength, and $\mathcal{B}\subset\mathbb{R}^{2}$ the evaluated band.
Written in a common form, a metric $M$ is
\begin{equation}
  M \;=\; \frac{1}{N}\int_{\mathcal{B}}
     \Phi\!\left[\, \rho(\vec f)\,\MTF^{\,p}(\vec f)\,\right]\dd^{2}\!f\,,
  \label{eq:unified}
\end{equation}
where $\rho$ is a weighting kernel, $p$ the power to which the transfer
function enters, and $\Phi$ a pointwise nonlinearity. The normalisation
$N$ is the same integral taken over $\MTF_{\dlim}$ for the referenced
metrics, and $N=1$ for the absolute ones. The four candidates
are distinguished solely by these choices, as Tab.~\ref{tab:family}
summarises: the Strehl ratio and the OIG take $\rho\equiv1$, $\Phi=\mathrm{id}$
and $p=1$ or $p=2$, normalised to the diffraction limit. The information
capacity takes $p=2$, the noise-weighted kernel $\rho=\mu^{2}/\NPS$ and the
logarithmic nonlinearity of the Shannon--Hartley theorem. The
ideal-observer SNR takes $p=2$, $\Phi=\mathrm{id}$ and the kernel
$\rho=|G|^{2}/\NPS$ that carries the spectrum of the object to be detected.
Fig.~\ref{fig:integralidea} shows the same thing graphically: one and the
same system MTF in all four panels, each metric the area under a different
function of it, and MTF50 one abscissa value.

\begin{table*}[t]
  \caption{The four integral metrics written in Eq.~\eqref{eq:unified},
    with MTF50 as the single-point metric they are meant to displace. Each metric
    integrates the transfer function raised to the power $p$, weighted by a
    kernel $\rho$, after a pointwise nonlinearity $\Phi$, and is optionally
    normalised to a reference. $\MTF_{\dlim}$ is the diffraction-limited
    reference at the same f-number and wavelength, $\NPS$ the noise power
    spectrum, $\mu$ the mean linear signal and $G$ the Fourier transform of
    the difference between object and background. The Strehl ratio, the OIG
    and $\SNRi$ are given in their two-dimensional forms. The capacity is
    defined along the orientation of the measured edge, up to the Nyquist
    frequency of \SI{0.5}{\cyclesperpixel}. The columns ``also needs'' and
    ``measured on'' state what each metric costs in practice.}
  \label{tab:family}
  \centering
  \small
  \renewcommand{\arraystretch}{1.2}
  \setlength{\tabcolsep}{4pt}
  \resizebox{\textwidth}{!}{%
  \begin{tabular}{@{}lllllllll@{}}
    \toprule
    Metric & Definition & $\Phi$ & $p$ & $\rho$ & Reference & Also needs
      & Measured on & Source\\
    \midrule
    MTF50 & $\MTF(f_{50})=\tfrac12$
      & \multicolumn{3}{l}{\emph{single point}}
      & --- & --- & optics / camera & \\[1.2ex]
    Strehl ratio
      & $\displaystyle \SR=\frac{\iint \MTF\,\dd^{2}\!f}
                                {\iint \MTF_{\dlim}\,\dd^{2}\!f}$
      & id & 1 & $1$ & diffr.\ limit & --- &
      optics / camera & \cite{strehl1894,goodman}\\[3.2ex]
    OIG
      & $\displaystyle \OIG=\frac{\iint \MTF^{2}\,\dd^{2}\!f}
                                 {\iint \MTF_{\dlim}^{2}\,\dd^{2}\!f}$
      & id & 2 & $1$ & diffr.\ limit & --- &
      optics / camera & \cite{wolf2023}\\[3.2ex]
    Capacity
      & $\displaystyle C=\int_{0}^{1/2}\!\log_{2}\!\left(1+\mu^{2}\,
          \frac{\MTF^{2}(f)}{\NPS(f)}\right)\dd f$
      & $\log_2(1+\cdot)$ & 2 & $\mu^{2}/\NPS$ & --- & $\NPS$ &
      camera & \cite{koren2023,koren2024}\\[3.2ex]
    Ideal obs.
      & $\displaystyle \SNRi^{2}=\iint |G(\vec f)|^{2}\,
          \frac{\MTF^{2}(\vec f)}{\NPS(\vec f)}\,\dd^{2}\!f$
      & id & 2 & $|G|^{2}/\NPS$ & --- & $\NPS$, task &
      camera & \cite{icru54,kane2019,jenkin2019}\\[1.6ex]
    \bottomrule
  \end{tabular}}
\end{table*}

The form is wider than the four candidates. Barten's SQRI
(Sec.~\ref{sec:lineage}) is the same construction with $p=1$, the
square-root nonlinearity $\Phi=\sqrt{\;\cdot\;}$ and the weighting kernel
$\rho=1/m_t$, where $m_t$ is the modulation threshold of the eye, i.e.\ the
reciprocal of the CSF \cite{barten1990}. Eq.~\eqref{eq:unified} thus
contains the classical human-observer metric as a special case, and the
four candidates differ from it not in kind but in the weighting kernel:
the diffraction limit, the noise power spectrum, or the spectrum of the
object to be detected, in place of the contrast sensitivity of the eye.
That is the precise sense in which these metrics are \emph{machine}
observer metrics.

Two remarks on the domain. First, Eq.~\eqref{eq:unified} is written in two
dimensions because that is where the classical identities hold
(Secs.~\ref{sec:strehl} and~\ref{sec:oig}) and where an object spectrum
lives (Sec.~\ref{sec:snri}). A slanted-edge measurement, however, yields a
one-dimensional SFR along one orientation, i.e.\ a slice
$\MTF(f_x,0)$ of the two-dimensional MTF, and the literature accordingly
also uses one-dimensional versions of the same integrals. The two are not
the same quantity. Second, evaluated on an optical MTF -- from a
wavefront measurement or from the design -- the band $\mathcal{B}$ runs to
the optical cut-off and the result is a property of the optics alone.
Evaluated on a measured camera SFR it is truncated at the Nyquist
frequency and already contains the pixel-aperture MTF, so the result is a
property of optics and sensor together (Sec.~\ref{sec:oig}).

\subsection{Strehl ratio}\label{sec:strehl}

The Strehl ratio is the two-dimensional integral of the MTF relative to
that of the diffraction-limited system,
\begin{equation}
  \SR \;=\; \frac{\displaystyle\iint \MTF(\vec f)\,\dd^{2}\!f}
             {\displaystyle\iint \MTF_{\dlim}(\vec f)\,\dd^{2}\!f}
  \;\simeq\; \frac{|h(\vec 0)|^{2}}{|h_{\dlim}(\vec 0)|^{2}}\,,
  \label{eq:strehl}
\end{equation}
where $|h|^{2}$ denotes the intensity PSF normalised to unit volume
\cite{goodman}. The right-hand side is the classical definition, the peak
of the aberrated PSF relative to that of the diffraction-limited one. The
two agree exactly for a symmetric PSF and to good approximation for the
small aberrations of a production-tolerance window, and the MTF form has
the practical advantage that it can be evaluated from an SFR measurement.
In the notation of Eq.~\eqref{eq:unified} this is $\Phi=\mathrm{id}$, $p=1$,
$\rho\equiv1$, referenced.

Wolf et al.\ \cite{wolf2023} write the Strehl ratio per axis, as the
one-dimensional integral $\int\MTF(f_{x})\,\dd f_{x}$ over one slice of
the MTF, normalised to the diffraction-limited slice. That quantity is
what a slanted edge of one orientation delivers, and it is a legitimate
member of the family -- but it is not Eq.~\eqref{eq:strehl}. By the
Fourier-slice theorem the integral of a slice of the transfer function
gives the
\emph{line} spread function at zero, $\int h(0,y)\,\dd y$, not the PSF at
zero. The per-axis Strehl ratio therefore measures the energy along one
line through the PSF rather than at its peak.

Standard practice in astronomical and lithographic optics for more than a
century, the application of the Strehl ratio to ADAS optics is recent, and
Wolf et al.\ appear to be the first to correlate it with the performance
of a perception network. For production use the relevant property is that
the reference is analytic, fixed by the f-number and the wavelength of the
system under test, so no reference camera has to be maintained. The
Strehl ratio is linear in the MTF, and therefore reports only how much
energy is left in the core of the PSF. It is blind to the shape of that
PSF, which is what motivates the OIG.

\subsection{Optical informative gain}\label{sec:oig}

Because the MTF is the characteristic function of the intensity
distribution in the image plane, it determines the moments of that
distribution. The Strehl ratio, being linear in the MTF, is insensitive to
the higher moments. Wolf et al.\ therefore introduced the optical
informative gain \cite{wolf2023}, which in two dimensions reads
\begin{equation}
  \OIG \;=\;
  \frac{\displaystyle\iint \MTF^{2}(\vec f)\,\dd^{2}\!f}
       {\displaystyle\iint \MTF_{\dlim}^{2}(\vec f)\,\dd^{2}\!f}
  \;=\;
  \frac{\displaystyle\iint |h(\vec x)|^{4}\,\dd^{2}\!x}
       {\displaystyle\iint |h_{\dlim}(\vec x)|^{4}\,\dd^{2}\!x}\,,
  \label{eq:oig}
\end{equation}
the second identity following from Plancherel's theorem. The OIG is the
energy of the intensity PSF relative to that of the diffraction-limited
PSF. It responds to the width and orientation of the PSF and not only to
the energy remaining in its core. Two lenses whose PSFs differ in shape
but carry the same core energy receive the same Strehl ratio and
different OIG values. In Eq.~\eqref{eq:unified} this is the step from $p=1$
to $p=2$, and it prefigures the noise-weighted metrics, both of which are
quadratic in the MTF as well. Wolf et al.\ again evaluate per axis,
$\int\MTF^{2}(f_{x})\,\dd f_{x}$, which by Plancherel is the energy of
the line spread function of that orientation, not of the PSF.

Neither the Strehl ratio nor the OIG requires noise information, which is
what separates them from the two metrics that follow. Both do, however,
depend on the domain of integration. Evaluated on an optical MTF, from a wavefront measurement or from
the optical design, the domain runs to the optical cutoff and the result is
a property of the optics alone. Evaluated on a measured camera SFR the
domain is truncated at the Nyquist frequency, and the SFR already contains
the pixel-aperture MTF, so the number is then a property of optics and
sensor together. Wolf et al.\ state this for the OIG and treat it as a
feature: the metric reports the photonic energy that the given sensor can
spatially discriminate, relative to the diffraction-limited case.

For a written specification it is a hazard. The denominator has to be
truncated at the same frequency and constructed under the same convention as
the numerator -- in particular, whether the diffraction-limited reference
includes the pixel-aperture MTF changes the number, and \cite{wolf2023}
does not specify it. Two laboratories applying Eq.~\eqref{eq:oig} to the same
camera can therefore report different values. For a metric proposed as an
inspection limit that ambiguity has to be closed before the metric can be
written into a specification at all.

Both Eqs.~\eqref{eq:strehl} and~\eqref{eq:oig} are normalised to the
diffraction-limited case, so neither is reference-free in the strict
sense. The defensible distinction is what the reference is \emph{used
for}. The Strehl ratio is a ratio of first moments and reports only how
much energy is left in the core relative to the ideal. The number is
meaningless without the reference. The OIG is a ratio of second moments,
so its numerator $\iint\MTF^{2}$ is an informative quantity on its own and
the denominator serves only to normalise it to $[0,1]$. Neither has been
seen evaluated against a \emph{measured} reference camera, and there is no
reason to do so: the analytic ideal MTF is available for every f-number
and wavelength, and a real reference would only contribute its own
aberrations.

\subsection{Information capacity}\label{sec:infocap}

The most developed of the four treats the camera as a Shannon
communication channel \cite{shannon1948,koren2023,koren2024}. For an
additive Gaussian channel of bandwidth $W$ with signal power $S$ and noise
power $N$, the Shannon--Hartley relation gives the maximum error-free rate
\begin{equation}
  C \;=\; W \log_2\!\left(1+\frac{S}{N}\right)
    \;=\; \int_{0}^{W} \log_2\!\left(1+\frac{S(f)}{N(f)}\right)\dd f\,,
  \label{eq:shannon}
\end{equation}
with $C$ in bits per pixel once the frequency axis is that of a camera. On
a slanted edge of peak-to-peak amplitude $\Vpp$, the average signal power
is $S_{\mathrm{avg}}(f) = \Vpp^{2}\,\MTF^{2}(f)/12$ -- which is what puts
the MTF inside the logarithm -- and the integration runs to the Nyquist
frequency of \SI{0.5}{\cyclesperpixel},
\begin{equation}
  C \;=\; \int_{0}^{1/2}
     \log_2\!\left(1+\frac{S_{\mathrm{avg}}(f)}{N(f)}\right)\dd f\,.
  \label{eq:c4}
\end{equation}
Measuring $N(f)$ in the presence of the signal is the step that made these
metrics practical \cite{koren2024}: inverting the ISO~12233 binning
procedure \cite{iso12233} yields a nearly noise-free replica of the edge
region, whose difference to the original is a noise image from which the
noise power spectrum $\NPS(f)$ follows. All noise-aware metrics are built
on the kernel
\begin{equation}
  K(f) \;=\; \frac{\SFR^{2}(f)}{\NPS(f)}\,,
  \label{eq:kernel}
\end{equation}
which is invariant under uniform electronic filtering, because sharpening
or low-pass filtering scale $\SFR^{2}$ and $\NPS$ identically. With the
mean linear signal $\mu$, the noise equivalent quanta and the corresponding
information capacity are
\begin{align}
  \NEQ(f) &= \mu^{2}\,\frac{\SFR^{2}(f)}{\NPS(f)} = \mu^{2} K(f)\,,
  \label{eq:neq}\\
  C_{\NEQ} &= \int_{0}^{1/2} \log_2\!\left(1+\mu^{2}K(f)\right)\dd f\,.
  \label{eq:cneq}
\end{align}
In Eq.~\eqref{eq:unified} this is $p=2$, $\rho=\mu^{2}/\NPS$ and
$\Phi=\log_{2}(1+\cdot)$, absolute. Conceptually this is the decisive
shift, panel~(c) of Fig.~\ref{fig:integralidea}: MTF50 is a single point
on a curve, whereas the information capacity is the \emph{area} under a
frequency-weighted SNR curve, and thus captures sharpness, contrast and
noise jointly. The kernel $K(f)$ is, up to a factor, the noise-equivalent
quanta of the medical-imaging literature
\cite{icru54,cunningham1999,keelan2016}, which is where the photographic
and medical lineages of Sec.~\ref{sec:lineage} meet.

Three properties matter for the intended use. First, $\NPS(f)$ presupposes a
sensor. The Strehl ratio and the OIG can be evaluated on the optics alone, or
on a simulated wavefront during design, whereas the information capacity, the
NEQ and $\SNRi$ require a complete camera including its noise behaviour. For
EOL testing that is convenient, since the device under test \emph{is} a
complete camera, but it rules these metrics out for incoming-goods inspection
of bare lenses.

Second, $K(f)$ is invariant under uniform linear filtering, because
sharpening and low-pass filtering scale $\SFR^{2}$ and $\NPS$ by the same
factor. This is the property behind the near-constant capacity across the
filter settings of \cite{koren2024}, Tab.~2, discussed in
Sec.~\ref{sec:fail}, and it is the reason the capacity qualifies the optics
and sensor rather than the filter settings of the ISP. The invariance has
a limit that Koren states himself. It holds for uniform, linear filtering
that removes no information. Nonuniform processing such as bilateral
filtering, which sharpens near edges and smooths elsewhere and is standard
in consumer pipelines, raises the measured capacity while removing
information, and the noise-image measurement is not valid for it
\cite{koren2024}.

Third, two measurement routes exist, which is missing from every summary of
the field so far and matters for EOL. Koren's route
\cite{koren2023,koren2024} inverts the ISO~12233 binning \cite{iso12233} to
obtain $\NPS$ from a slanted edge. Jenkin and Artmann \cite{jenkin2024}
instead obtain both MTF and $\NPS$ from a single dead-leaves (spilled-coins)
target and validate $\NEQ$ against simulation and against real cameras, in
the RAW domain and after the image signal processor. The consequences are
practical: one compact target instead of an edge plus a uniform patch, a
target statistically much closer to natural scenes, and a route that survives
the ISP. For a production tester with limited chart area and a fixed tact
time, that difference may decide which metric is adoptable at all.

\subsection{Ideal-observer SNR}\label{sec:snri}

The ideal-observer signal-to-noise ratio asks a different question: not how
much information the channel carries, but how detectable a specific object
is. Introduced in ICRU Report~54 \cite{icru54} and brought to automotive
imaging by Kane and Skorka \cite{kane2019,skorka2020} and by Jenkin
\cite{jenkin2019}, it is best evaluated in its two-dimensional form
\cite{koren2024},
\begin{equation}
  \SNRi^{2} = \iint |G(\vec f)|^{2}\,
              \frac{\SFR^{2}(f)}{\NPS(f)}\,\dd^{2}\!f\,,
  \label{eq:snri}
\end{equation}
with $G$ the two-dimensional Fourier transform of the difference between
object and background, and $\SFR$ and $\NPS$ measured along one
orientation and taken to be rotationally symmetric
(Sec.~\ref{sec:common}). For the
rectangular target of width $w$ and aspect ratio $k$ used in practice,
$g(x,y) = \Vpp\,\mathrm{rect}(x/w)\,\mathrm{rect}(y/kw)$, so that
\begin{equation}
  G(\vec f) = k w^{2} \Vpp\,
    \frac{\sin(\pi w f_x)}{\pi w f_x}\,
    \frac{\sin(\pi k w f_y)}{\pi k w f_y}\,.
  \label{eq:grect}
\end{equation}
In Eq.~\eqref{eq:unified} this is $p=2$, $\Phi=\mathrm{id}$ and
$\rho=|G|^{2}/\NPS$, absolute. Two consequences follow immediately. First,
$\SNRi$ is not a single number but a curve over object size $w$
(panel~(d) of Fig.~\ref{fig:integralidea}). A single number requires a committed
target size. Second, comparing Eq.~\eqref{eq:snri} with Eq.~\eqref{eq:oig} shows
that the OIG is the special case of the ideal-observer SNR for a flat
object spectrum and white noise, normalised to the diffraction limit --
which is why the two behave so similarly in practice, and which is the key
structural observation behind Eq.~\eqref{eq:unified}.

The object spectrum is to the machine observer what the CSF is to the
human one. In Barten's SQRI the MTF is weighted by the sensitivity of the
eye (Sec.~\ref{sec:common}). In Eq.~\eqref{eq:snri} it is weighted by
$|G|^{2}$, the frequency content of what is to be found. Both state which
spatial frequencies matter, and both thereby turn a transfer function into
a statement about an observer. The difference lies in where the weighting
comes from. The CSF is a property of the observer: one band-pass curve,
fixed in cycles per degree at the eye, measured once and valid for every
image. $|G|^{2}$ is a property of the task. It is fixed in cycles per
\emph{object}, not per pixel, so on the sensor it scales inversely with
the image size of the object: a pedestrian at twice the distance presents
the same spectrum stretched to twice the frequency, and with less signal
energy. There is therefore no single ``object CSF'' but a family of them,
one per object class and distance, and the band of the MTF that matters
moves with it, as panel~(d) of Fig.~\ref{fig:integralidea} shows. This is
the precise content of the remark in Sec.~\ref{sec:intro} that the
sensitivity function of a CV system is not fixed.

Two caveats apply. $|G|^{2}$ is the weighting of the \emph{ideal} observer
for that object, not of the network trained to find it. How far a learned
detector weights spatial frequencies as the object spectrum suggests is an
empirical question (Sec.~\ref{sec:evsnri}). And the rectangle of
Eq.~\eqref{eq:grect} is a placeholder that carries the size of an object
but none of its structure. Spectra of real object classes, measured from
annotated image data, are the natural replacement, which to the best of our knowledge has not been performed as a study so far. 

The naming is inconsistent across the three literatures. Koren writes $\SNRi$ for the ideal-observer SNR \cite{koren2024}.
Jenkin writes $\mathrm{SNR}_{I}$ and calls it the detectability index
\cite{jenkin2019}. The medical literature calls it $d'$ \cite{icru54}.
They are the same quantity, and $\SNRi$ is used throughout here.

Three further consequences follow. Reducing $\SNRi$ to a single number requires a
committed target size \emph{and} contrast, and that commitment is a
statement about the driving task rather than about the camera. It is not
obvious who in the supply chain owns it. The dependence on the image
signal processor (ISP) needs care. Eq.~\eqref{eq:snri} is built on the
same kernel $K(f)$ as the capacity, so by definition it is equally
invariant under uniform linear filtering: an observer that whitens the
noise itself gains nothing from a filter applied beforehand. Koren
nevertheless reports that the \emph{measured} $\SNRi$ responds to such
filtering. Across the five filter settings of his Tabs.~2 and~3 it varies
by about \SI{3.5}{\decibel} while the capacity stays within
\SI{7}{\percent}, low-pass filtering raising it and strong sharpening
lowering it, and he recommends it for ISP tuning on that basis
\cite{koren2024}. That difference is one of measurement, not of
definition, and the source does not resolve where it comes from. And for a unity MTF and pure shot
noise, Eq.~\eqref{eq:snri} reduces to the Rose model \cite{rose1948,jenkin2019},
\begin{equation}
  \SNRi = c\,\sqrt{\bar q A}\,,
  \label{eq:rose}
\end{equation}
with contrast $c$, mean quanta per unit area $\bar q$ and object area $A$:
the family has a classical limit. The associated Rose criterion,
$\SNRi \gtrsim 5$ for reliable detection, is one of only two absolute
criteria available anywhere in this family. The other is the saturation
knee of Sec.~\ref{sec:evidence}. Every other metric considered here yields
a comparison between systems, not a limit, which makes this the single most
relevant property for setting an EOL threshold.

\subsection{A different class: contrast transfer accuracy}
\label{sec:cta}

Two related families lie outside the scope of the family in
Tab.~\ref{tab:family}, and we include a brief discussion how they relate to this work.  Contrast transfer
accuracy (CTA), until recently called contrast detection probability (CDP)
and first proposed by Geese et al.\ \cite{geese2018}, is the detectability
metric the IEEE~2020 group pursued. For a given scene contrast at a
given luminance it reports the probability that the camera reproduces that
contrast inside a tolerance band. The result is a heat map over luminance and
contrast, deliberately independent of which component is under test -- lens,
sensor, or windshield \cite{ie-cta}. It carries no spatial-frequency axis and
answers a different question, namely whether contrast information survives
the tone and noise behaviour of the system at all: flare, HDR stitching, and
the SNR drops between stitched exposures. It thereby fixes a floor below
which no amount of sharpness helps.

The frequency of correct resolution (FCR) does carry a frequency axis, but it
comes from the detection--recognition--identification tradition of
electro-optical systems rather than from photographic metrology. Proposed by
Landeau and Swiathy \cite{landeau2017,landeau2020}, it is measured on a
multi-scale fractal target built from randomly oriented corner-point
patterns: each scale of the target corresponds to one spatial frequency, and
the FCR is the highest frequency at which the camera still reproduces the
pattern orientation correctly in half of the cases. It is therefore a
threshold on the frequency axis rather than an integral over it, and shares
with MTF50 the property of reducing the whole response to a single
frequency, the difference being that the threshold is set by a recognition
task rather than by a contrast value.

Neither metric integrates over spatial frequency, which is the property
the four metrics of this section have in common. Both are complementary to
that family rather than competitors, and the evidence for treating them
separately is not merely structural. Jenkin \cite{jenkin2019} compares CDP
directly against the detectability index and finds that while CDP gives a
first-order ranking of camera systems under constraints, it fails to track
detector performance for negative-contrast targets and is relatively
insensitive. \cite{jenkin2021} shows that the contrast signal-to-noise
ratio (CSNR) yields information in illumination and contrast regimes where
CDP saturates. Klein et al.\ \cite{klein2023} tested CDP, CSNR and FCR
against a character-recognition task and obtained Pearson correlations
above \num{0.8} for adequately sized objects, but a degrading correlation
once object size varies. They conclude that a metric combining
spatial-frequency information \emph{and} contrast reproduction is what is
required.

The two noise-aware metrics of Tab.~\ref{tab:family} answer a large part
of that call. $K(f)$ multiplied by a squared signal amplitude is a contrast
signal-to-noise ratio at each spatial frequency, and $\SNRi$ adds the
object size through $|G|^{2}$. For a target much larger than the point
spread function $|G|^{2}$ concentrates at $f=0$, and
Eq.~\eqref{eq:snri} reduces to contrast times the square root of the
target area over the noise, which is in essence the CSNR. The CSNR is in
that sense the zero-frequency limit of $\SNRi$, and $\SNRi$ its
frequency-resolved generalisation.

What remains is the origin of the contrast. The MTF is normalised at zero
frequency and is therefore blind by construction to whatever changes the
contrast of a large patch: veiling glare, the tone curve, the
signal-to-noise drops at the transitions of a high-dynamic-range sensor,
clipping. The capacity and $\SNRi$ take the signal amplitude as given,
from one linearised edge of fixed contrast at one exposure. The
contrast-reproduction metrics sweep scene contrast and luminance over the
dynamic range and take the contrast as delivered. The combination Klein et
al.\ ask for is thus less a new metric than a measurement protocol:
$\SNRi$ evaluated across contrast and luminance, with the amplitude as
reproduced rather than as linearised.

\subsection{Comparing the metrics}\label{sec:compare}

Tab.~\ref{tab:family} is intended to be read along three axes, each of
which constrains where in the supply chain a metric can be applied. The
first is what has to be present to measure it. The Strehl ratio and the
OIG require no noise information and can therefore be evaluated on a lens
before a sensor is attached, or on a simulated wavefront during design.
Measured instead on a complete camera they become sensor-dependent as well,
for the reasons given in Sec.~\ref{sec:oig}. The information capacity
requires a complete camera including an image sensor, since it requires a
noise power spectrum to form a frequency-dependent SNR. $\SNRi$ requires
the same. Two stages of the supply chain -- lens and camera module -- are
thus served by different subsets of the family. Within the camera module
the two noise-aware metrics are, by the invariance of $K(f)$, insensitive
to uniform linear filtering in the ISP, but not to its nonlinear
processing (Secs.~\ref{sec:infocap} and~\ref{sec:snri}).

The second axis is whether a reference is needed. The Strehl ratio and the
OIG are normalised to the analytic diffraction limit, while the
information capacity and $\SNRi$ are absolute, in bits per pixel and in
standard deviations respectively. Only the absolute metrics can in
principle carry an absolute limit. The referenced ones yield a comparison
to the ideal, which is a ranking.

The third axis is whether a detection task has to be committed to, which
only $\SNRi$ requires, through the object spectrum $G$. That commitment is
the price of the one metric in the group that carries an absolute detection
criterion, and it moves part of the specification from the camera supplier
to whoever owns the driving task.

\section{Experimental Evidence}
\label{sec:evidence}

Good values in optical quality metrics are not the goal. The goal is robust
performance of the CV algorithm, which is the basis of a reliable
driver-assistance function. The integral metrics arose from the gap
described in Sec.~\ref{sec:fail}, and this section collects the published
evidence that they close it. It is organised by metric, and it is followed
by an assessment of what that evidence does and does not show
(Sec.~\ref{sec:critical}) and of what an inspection limit would
additionally require (Sec.~\ref{sec:discussion}).

\subsection{Windshield aberrations and semantic segmentation}
\label{sec:evwolf}

Wolf et al.\ \cite{wolf2023} examined how the wavefront aberrations
introduced by a car windshield affect a perception network. They measured
the wavefront of a sample windshield with a Shack--Hartmann sensor,
parameterised it by Zernike coefficients restricted to second order --
defocus and the two astigmatisms, explicitly excluding coma and trefoil --
and propagated it through a Fourier-optics threat model to degrade KITTI
images. An HRNet and a non-public multi-task network from CARIAD were
evaluated using the mean intersection over union (mIoU) and the mean
expected calibration error (mECE). Four optical merit functions were
computed for each windshield state: refractive power, MTF at half the
Nyquist frequency, Strehl ratio and OIG, the last three per axis
(Sec.~\ref{sec:strehl}).

The reported results show that from the current measurement standard for
windshields -- refractive power -- CV performance does not correlate at
all. The same holds for the MTF at half Nyquist: from it the performance
cannot be inferred unambiguously. The Strehl ratio and the OIG, by
contrast, exhibit a monotonic functional relationship to both benchmark
metrics within the stated uncertainty intervals (their Fig.~7): monotone
in the mean, with a spread that is not yet explained. Their Fig.~4 makes
the same point differently: binned by metric value, the statistical mass
of the network performance is much more tightly clustered for Strehl and
OIG than for the MTF at half Nyquist. A Shapley sensitivity analysis
(their Fig.~6) attributes the largest share of the variation of all three
merit functions to the defocus coefficient, with similar codomains but
slightly different distributions for MTF, Strehl and OIG -- consistent
with the three metrics weighting the same aberrations differently. The
authors themselves note that quality-assurance use would require the
metric to be bijective, and that this remains to be shown.

\subsection{Information capacity and object detection}
\label{sec:evgeever}

Geever et al.\ \cite{geever2026} tested the information capacity against
object detection under controlled conditions. A
purpose-built \emph{synthetic} target carries a rotated square for the
slanted edge and \num{105} rendered objects -- two pedestrian views, a car
and a cyclist -- in a range of sizes, so that image quality and detection
performance are measured on the same image. Quality was degraded by four
parameters, background level, contrast factor, Gaussian blur kernel size and
Gaussian blur sigma, giving \num{1400} permutations, with Poisson shot noise
added at a level held \emph{fixed} throughout. There is no lens PSF and no
optical aberration in the pipeline. The Shannon information capacity (SIC)
and the MTF were measured with Imatest, and four detectors pre-trained on
COCO without transfer learning were evaluated: YOLOv10m, YOLOv10n, Faster
R-CNN with a ResNet50-FPN backbone, and RT-DETR.

The information capacity correlates with detection accuracy more strongly
than MTF50 does on every measure the authors report. The Spearman rank
correlation lies between \num{0.89} and \num{0.98} across the four
detectors, against \num{0.65} for MTF50. The mutual information between
metric and accuracy is \SI{1.67}{\bit} for the capacity against
\SI{0.55}{\bit} for MTF50, the cleanest of the three comparisons and itself
information-theoretic. A Hill-equation fit reaches $R^{2}>0.8$ for all four
detectors and $>0.9$ for three of them, against $R^{2}=0.62$ for MTF50.

Detection accuracy as a function of the capacity is not linear but saturates. For all four
detectors accuracy rises steeply from zero up to a knee at
$\mathrm{SIC}\approx\SI{0.25}{\bit\per\pixel}$ and is nearly flat beyond
it, which is why the authors fit the Hill equation, a saturation curve. They float the knee as a candidate minimum
threshold: above it, accuracy can be expected to be at least a stated
value. A complex (spilled-coins) background shifts the Hill curve to the
right while raising its maximum: a busier scene needs a better camera for
the same performance. Imatest is carrying these metrics into ISO/TC42 as
the draft standard ISO~23654 \cite{iso23654}, and the authors connect the
capacity to ISO~21448 \cite{iso21448} as a possible online indicator of
degraded operating conditions.

\subsection{Ideal-observer SNR and matched-filter detection}
\label{sec:evsnri}

For $\SNRi$ the evidence has a different character. The metric is derived
from a detection task, so its natural reference is a detector that is
itself optimal, and two studies provide that.

Skorka and Kane \cite{skorka2020} captured a 1951 USAF resolution target
with three CMOS image sensors of different pixel size across a range of
illumination levels, and compared the normalised cross-correlation of a
matched filter on the tribar patterns with $\SNRi$ computed from the
measured MTF and noise power spectrum. Both methods rank the three sensors
alike, the \SI{2.2}{\micro\metre} pixel performing best except at high light
levels and large pattern size, where the larger pixel catches up. The
correspondence is closer than a ranking: $\SNRi$ crosses the value \num{5}
at approximately the brightness at which the measured cross-correlation
reaches \num{0.95} for the two largest patterns, and that transition moves
to higher illumination as the pattern shrinks, so a smaller object requires
a higher signal-to-noise ratio for the same probability of detection.
Jenkin \cite{jenkin2019} obtains the same result within a simulated imaging
model: predicted $\SNRi$ closely follows measured matched-filter
performance.

What is missing is the step from an optimal detector to a learned one. No
study appears to have correlated $\SNRi$ with the performance of a neural
network on automotive data.

The gap matters because a neural network is not an ideal observer, and the
difference has been quantified outside automotive imaging. Reith and Wandell
\cite{reith2020} compared a ResNet-18 with a Bayesian ideal observer and
found the network reaching optimal sensitivity for harmonic patterns, for
several classes of natural signals including faces, and for search over
multiple candidate locations, but falling well below optimal for certain
complex textures. Omer et al.\ \cite{omer2020} report that a CNN often
approaches ideal-observer performance on a texture-detection task, and
construct counterexamples in which a full-rank linear transform pushes it
below the ideal observer even in the limit of unlimited training data and
network depth. They also observe that image compression, which can only
leave ideal-observer performance unchanged or degrade it, can \emph{improve}
the performance of the network, particularly when training data are scarce.

This leaves $\SNRi$ in a particular position. It is the best founded of the
four metrics, being the only one derived from a detection task and the only
one carrying an absolute criterion, and at the same time the least validated
against the kind of observer that automotive perception actually uses.

\subsection{A critical look at the evidence}\label{sec:critical}

The two correlation studies establish that an integral metric predicts
network performance better than MTF50 does within the degradation family
each of them varied. Three observations qualify what follows from that.

First, \emph{the degradation families are low-dimensional and monotone.}
Wolf et al.\ vary second-order Zernike coefficients only, explicitly
excluding coma and trefoil. Geever et al.\ vary two contrast and two
Gaussian-blur parameters at fixed noise. Within such a family almost any
smooth monotone functional of the MTF will correlate with performance, and
an integral functional will correlate better than a single-point read-out
in part because it is smoother and less sensitive to measurement noise.
That is a real advantage -- smoothness is worth having in a production
metric -- but it is a weaker claim than ``integral metrics capture what the
network uses''.

Second, \emph{isotropic Gaussian blur is not a lens.} Real production
tolerances produce field-dependent, asymmetric, non-Gaussian PSFs, and
physically realistic optics and Gaussian blur degrade detection differently
\cite{mueller2022,dornik2026}. The anisotropy of such a PSF is exactly what a one-dimensional read-out
along one edge orientation cannot see. The one degradation family a
production metric has to survive is therefore the one the validation so far
excluded.

Third, \emph{the decisive experiment is missing.} Comparing genuinely
heterogeneous degradations at \emph{matched} integral-metric value -- what
a production population actually delivers -- has not been published.
M\"uller and Braun \cite{mueller2023} come closest, and found the
correlation weakest in exactly that regime.

The literature therefore establishes necessity but not sufficiency: a
single-point metric has been shown to be insufficient, and no particular integral metric
has yet been shown to be adequate. 
Geever et al.\ notice this themselves and list exactly these items as future work -- adding realistic
optical aberrations to the generation pipeline, more complex noise models,
and determining the conditions under which the metric loses its predictive
power, ``real-world noise, lens blur etc.'' -- and Wolf et al.\ name
bijectivity as the open requirement.

\subsection{From correlation to inspection limit}
\label{sec:discussion}

Returning to the three requirements of Sec.~\ref{sec:scalar}, and adding
those that the analysis of Sec.~\ref{sec:metrics} has brought to light,
the candidates measure up as follows.

\emph{One number per device.} All four metrics are scalars, or reduce to
scalars once a task is committed to, so the first requirement is met.
$\SNRi$ is the exception in kind: reducing the curve of
Fig.~\ref{fig:integralidea}(d) to a number requires a target size and
contrast, and that commitment is a statement about the driving task. Who
in the supply chain owns it -- the Tier-1 writing the camera
specification, or the OEM owning the function -- is not settled, and CTA
has the same problem.

\emph{Monotonicity across the tolerance window.} This is the requirement
that none of the four yet satisfies completely. The Strehl ratio and the
OIG are arguably monotonic in perception performance: Wolf et al.'s Fig.~7
shows a monotone trend in the mean with a spread that is not yet explained
(Sec.~\ref{sec:evwolf}), and the bijectivity a limit presumes is, in their
own words, the subject of future work. Geever et al.\ observe saturation,
which means that above the knee the capacity is not informative about
performance -- harmless for a lower limit, but it rules the metric out for
grading. Neither study varies the optics as a production population does,
with field-dependent and asymmetric PSFs rather than isotropic blur. This is a gap for the
industry to close on its concrete product, because only the industry has
the population.

\emph{Measurability at EOL.} Met for the Strehl ratio and the OIG, which
need only an SFR measurement that is already being made -- provided the
two-dimensional form is wanted, in which case two edge orientations are
needed and the convention questions of Sec.~\ref{sec:oig} have to be
closed. Plausible but not demonstrated for the two noise-dependent metrics:
the noise power spectrum has to be obtained within the tact time, and the
two routes of Sec.~\ref{sec:infocap} -- slanted edge with binning
inversion \cite{koren2024}, or a single dead-leaves target validated
post-ISP \cite{jenkin2024} -- differ precisely in chart area and in
robustness to the processing chain. The dead-leaves route is relevant
because it yields MTF and $\NPS$ from one target.

\emph{An absolute limit, not just a ranking.} Every metric in
Tab.~\ref{tab:family} yields a comparison unless an absolute criterion
exists. Two candidates do: the Rose criterion $\SNRi\gtrsim5$
\cite{rose1948,koren2024} and the saturation knee of the capacity-accuracy
curve \cite{geever2026}. The first is a statement about an ideal observer,
and Sec.~\ref{sec:evsnri} shows how far a network can be from one in both
directions. The second is empirical and specific to the detector, the
object set and the scene complexity that produced it. Neither is a
production limit yet, but they are the only routes from ``correlates'' to
``inspection limit'' currently on the table.

\emph{Referencing.} The Strehl ratio and the OIG need a diffraction-limited
reference. The analytic ideal MTF is available for any f-number and
wavelength, so a physical reference camera is neither needed nor advisable
(Sec.~\ref{sec:oig}). The OIG's numerator is informative on its own, which
argues mildly for the OIG over the Strehl ratio where one of the two is to
be chosen. Either is best evaluated in its two-dimensional form where the
measurement allows it (Sec.~\ref{sec:common}).

\emph{Optics or camera, and the ISP.} Tab.~\ref{tab:family} answers
which stage of the supply chain can be gated with which metric. The Strehl
ratio and the OIG qualify a lens alone. The capacity and
$\SNRi$ qualify a camera module. Both rest on $K(f)$ and are by definition
insensitive to uniform linear filtering in the ISP, which is what
separates them from MTF50. Neither is protected against nonlinear
processing, and the measured $\SNRi$ has been reported to respond to
linear filtering as well (Sec.~\ref{sec:snri}). A
specification can therefore name different metrics at different stages,
and the family structure of Eq.~\eqref{eq:unified} is what makes them
comparable.

\emph{Standardisation.} IEEE~2020 \cite{ieee2020} standardises the SFR
measurement all four metrics build on, and CTA. The ISO~23654 draft
\cite{iso23654} carries the capacity and $\SNRi$. A Tier-1 can already
today write an integral metric into a specification as a \emph{recorded}
characteristic without a limit, which is exactly what
Sec.~\ref{sec:summary} recommends.

\emph{The moving target.} Training on optical variation
\cite{mueller2026tpami,dornik2026} and joint optical-network design
\cite{tseng2021} shift the mapping any optical metric is supposed to
capture (Sec.~\ref{sec:movingtarget}). Within the family this affects the
metrics unequally: the optics-only metrics predict an upper bound on the
loss for a network that has not seen the aberration, and how much of that
predictive power survives augmentation is an open question in its own
right.

\section{Summary}\label{sec:summary}

The single number at end of line exists because the production process demands
it, not because it is the right physics. MTF50 satisfies two of the three
requirements a production characteristic must meet and is assumed to
satisfy the third, monotonicity in perception performance. The evidence of
Sec.~\ref{sec:fail} shows that assumption to be false at the resolution
that matters.

The emerging metrics keep the scalar property while integrating over the
full frequency response, and they are one family, Eq.~\eqref{eq:unified},
differing in a kernel, a power, a nonlinearity and a reference. All four are imports, and their pedigree in astronomical optics,
medical imaging and photographic information theory is the best argument
that they measure something real. The evidence that they predict network
performance is promising and incomplete: strong within low-dimensional,
monotone degradation families, untested against the heterogeneous,
anisotropic PSFs a production population delivers, and for $\SNRi$ not yet
tested against a learned observer at all. The missing ingredient is
correlation data from real production populations, which nobody can
produce except the industry itself.

Part of the gap can be closed without that data. How the four metrics
behave over a realistic aberration space, where they disagree, and how
illumination and image processing change their ranking can be established
by computation alone, and a comparison at matched metric value then tests
whether a metric predicts network performance. Both are under way and will
be reported separately.

Hence the recommendation this article puts to the community, and in
particular to those writing EOL specifications. Cameras should be
qualified with at least one integral metric alongside MTF/SFR now, before
any standard is finished and without initially attaching a limit to it.
The additional effort is modest -- for the Strehl ratio and the OIG it is
a further evaluation of an SFR that is already recorded -- and the
resulting data are the only route to a perception-aware inspection limit
grounded in production reality rather than in a simulation study. The
standardisation work in IEEE~2020 \cite{ieee2020} and the ISO~23654 draft
\cite{iso23654} will require exactly such data, and the correlations
cannot be reconstructed retrospectively from parts that were never
measured. Which of the four to record depends on where in the supply chain
the measurement is made, and Tab.~\ref{tab:family} is intended as a guide
to that choice rather than as a ranking. The argument is not that one of
these metrics is perfect yet, but that the single-point metric currently in use has
been shown not to be, and that the data needed to settle the question have
to start being collected. The debate this article is meant to open is
which of them, and against which limit.

\paragraph{Acknowledgement.}
The author thanks Dominik Werner Wolf, Robin Jenkin and Norman Koren for helpful discussions. 

\paragraph{Use of AI tools.}
The large language model Claude (Anthropic) was used to support the
literature research, the drafting and language editing of the text, and the
\LaTeX{} typesetting. All content, including every equation, number and
cited source, was reviewed and verified by the author, who takes full
responsibility for it.

\end{document}